%% file: main.tex
\documentclass[11pt]{article}
\usepackage[dvips]{graphicx}
\usepackage{enumitem}
\usepackage{amssymb}
\usepackage{color}
\usepackage{amsmath}
\usepackage{nicefrac}
\usepackage[left]{lineno}
\usepackage{hyperref}
\usepackage{adjustbox}
\usepackage{xspace}
\usepackage{multirow}
\usepackage{alphalph}
\usepackage{tabularx}
\usepackage[dvipsnames]{xcolor}
\usepackage{siunitx}
\DeclareSIUnit\clight{\text{\ensuremath{c}}}
\DeclareSIUnit[quantity-product = ]\percent{\char`\%}
\usepackage{makecell}
\usepackage{xspace} 
\usepackage{booktabs} 
\usepackage{caption} 
\usepackage{subcaption} 
\usepackage{orcidlink} 

\DeclareSIUnit\clight{\text{\ensuremath{c}}}
\DeclareSIUnit\MeVc{\mega\eV\per\clight}
\DeclareSIUnit\MeVcs{\mega\eV\per\clight\squared}
\DeclareSIUnit\GeVc{\giga\eV\per\clight}
\DeclareSIUnit\GeVcs{\giga\eV\per\square\clight}
\DeclareSIUnit\GeVscf{\square\giga\eV\per\clight\tothe{4}}
\DeclareSIUnit\MeVscf{\square\mega\eV\per\clight\tothe{4}}

\definecolor{blu}{rgb}{0.,0.,1.}
\definecolor{red}{rgb}{1.,0.,0.}
\definecolor{burgundy}{rgb}{0.5, 0.0, 0.13}
\definecolor{crimsonred}{rgb}{0.6, 0.0, 0.0}
\definecolor{persianblue}{rgb}{0.11, 0.22, 0.73}
\definecolor{forestgreen}{rgb}{0.13,0.35,0.13}

\newcommand{\kMnMM}{\mbox{$K^{+}\!\rightarrow\!\mu^{+}\nu\mu^{+}\mu^{-}$}\xspace}
\newcommand{\kMnMMi}{\mbox{$K^{+}\!\rightarrow\!\mu^{+}\nu\mu^{+}\mu^{-}(\gamma)$}\xspace}
\newcommand{\kMnMMg}{\mbox{$K^{+}\!\rightarrow\!\mu^{+}\nu\mu^{+}\mu^{-}\gamma$}\xspace}

\newcommand{\Ktpi}{$K_{3\pi}$\xspace}

\newcommand{\Kpimm}{$K_{\pi\mu\mu}$\xspace}
\newcommand{\Kmnmm}{$K_{\mu\nu\mu\mu}$\xspace}
\newcommand{\kPiMM}{\mbox{$K^{+}\!\rightarrow\!\pi^{+}\mu^{+}\mu^{-}$}\xspace}
\newcommand{\Bpimm}{$\mathcal{B}_{\pi\mu\mu}$\xspace}
\newcommand{\BpimmE}{\mathcal{B}_{\pi\mu\mu}}
\newcommand{\Bmnmm}{$\mathcal{B}_{\mu\nu\mu\mu}$\xspace}
\newcommand{\BmnmmE}{\mathcal{B}_{\mu\nu\mu\mu}}
\newcommand{\kLnLL}{$K^+\to\ell^+\nu\ell'^+\ell'^-$\xspace}
\newcommand{\kMnXXMM}{\mbox{$K^{+}\!\rightarrow\!\mu^{+}\nu X$, $X\!\rightarrow\!\mu^{+}\mu^{-}$}\xspace}

\newcommand{\BRprod}{$\mathcal{B}(K^{+}\!\rightarrow\!\mu^{+}\nu X)\times\mathcal{B}(X\!\rightarrow\!\mu^{+}\mu^{-})$\xspace}
\newcommand{\BRprode}{\mathcal{B}(K^{+}\!\rightarrow\!\mu^{+}\nu X)\times\mathcal{B}(X\!\rightarrow\!\mu^{+}\mu^{-})}
\newcommand{\substat}{_\mathrm{stat}}
\newcommand{\subsyst}{_\mathrm{syst}}
\newcommand{\subext}{_\mathrm{ext}}
\newcommand{\Ep}{$E_{\mathrm{LKr}}/p_{\mathrm{track}}$\xspace}

\newcommand{\figvspace}{\vspace{-7mm}}

\def\geant {\mbox{\textsc{Geant4}}\xspace}

\hypersetup{colorlinks, citecolor=crimsonred, linkcolor=blue, urlcolor=crimsonred}

\ExplSyntaxOn
\renewcommand{\thefootnote}{\prg_replicate:nn{\value{footnote}}{\relax*}}

\ExplSyntaxOff

\begin{document}
\centerline{\LARGE EUROPEAN ORGANIZATION FOR NUCLEAR RESEARCH}

%
\vspace{10mm} 
{\flushright{
CERN-EP-2026-322\\
8 December 2026\\
}}
\vspace{-30mm}

%
\vspace{40mm}

\begin{center}
\boldmath
{\bf {\Large\boldmath{First observation of the \kMnMM \space decay}}}

\unboldmath
\end{center}
\vspace{4mm}
\begin{NoHyper}
\renewcommand{\thefootnote}{\fnsymbol{footnote}}
\begin{center}
{\Large The NA62 Collaboration\footnote[1]{Corresponding author: A. Tomczak, email \href{mailto:atomczak@cern.ch}{atomczak@cern.ch}}}\\
\end{center}
\end{NoHyper}

\input{abstract}

\begin{center}
{\it To be submitted to Physics Letters B}
\end{center}


\newpage

\input{Introduction}

\input{Detector}

\input{DataSample}

\input{EventSelections}

\input{NormSigSamples}

\input{SignalModel}

\input{BackgroundModel}

\input{BRwithSyst}

\input{kMnXstudy}

\input{Conclusions}

\input{Acknowledgements}


\newpage

\input{Bibliography}
\newpage

\input{NA62phys_Run12Kmnmm_Nov2026}

\end{document}

%% file: abstract.tex
\begin{abstract}
The NA62 experiment has observed the \kMnMM decay for the first time, using data collected at the CERN SPS in 2017--2025.
From 12338 decay candidates with an estimated background of $1331 \pm 82$ events, the inclusive \kMnMMi branching ratio is measured to be $(1.295 \pm 0.021)\times 10^{-8}$. A search for a particle $X$ in the \kMnXXMM decay chain has also been performed. Upper limits on the decay rate and coupling parameter are established within two specific muonphilic force carrier models.
\end{abstract}

%% file: Introduction.tex
\section*{Introduction}

The \kLnLL decays, where $\ell^({}'^) = e, \mu$,
proceed through the $K^+\to\ell^+\nu\gamma^*$ process, where the off-shell photon converts into a $\ell'^+\ell'^-$ pair.
The decay rates and spectra depend on structure-dependent contributions associated with photon emission by the quarks, parametrised by a set of four form factors.
The theoretical description of these decays was originally developed within chiral perturbation theory ($\chi$PT)~\cite{Bijnens} and later within lattice QCD~\cite{LatticeTuo,LatticeGagliardi}. A complete lattice QCD calculation of the decay form factors was reported recently~\cite{LatticeFF,LatticeBR}.

The \kMnMM process (denoted \Kmnmm below) has remained unobserved to date.
A  $90\% \; \rm{CL}$ upper limit on the branching ratio of $4.1 \times 10^{-7}$ was established by the BNL-E787 experiment~\cite{kMnMMlimit}. The rates of the other three \kLnLL processes have been measured to $\mathcal{O}(10\%)$ precision by the BNL-E865 experiment~\cite{kLnEE,kEnMM}.

The first observation of the \Kmnmm decay is reported here, based on a dataset collected by the NA62 experiment at the CERN SPS in 2017--2025. The branching ratio for the decay, including the radiative component \kMnMMg, is measured assuming form factors as computed within the lattice QCD framework~\cite{LatticeFF} and using ${\cal O}(\alpha)$ radiative corrections. The rare decay \kPiMM (denoted \Kpimm below) is used as the normalization channel. A search for a  particle $X$ in the decay chain \kMnXXMM is also performed. Upper limits on \BRprod and constraints on the coupling of the muonphilic $X$ particle~\cite{kMnXXMM} are established for the first time.

%% file: Detector.tex
\section{Beam and detector}
\label{sec:det}

\begin{figure}[t]
\centering
\includegraphics[width=1.0\linewidth]{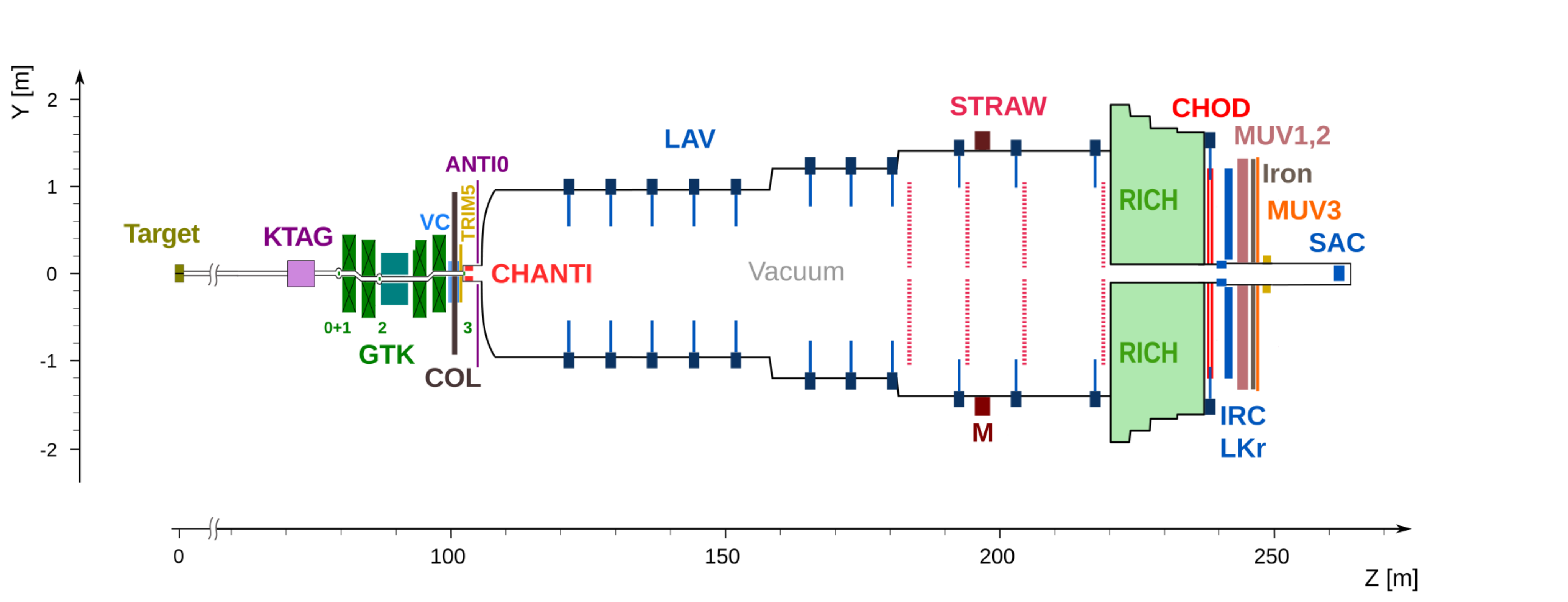}
\vspace{-8mm}
\caption{Schematic side view of the NA62 beamline and detector used from 2021 onwards.}
\label{fig:det}
\end{figure}

The NA62 beamline and detector layout~\cite{BeamDet} used from 2021 onwards is shown schematically in Figure~\ref{fig:det}. An unseparated \qty{75}{\GeVc} beam of $\pi^+$ (70\%), protons (23\%), and $K^+$ (6\%) is created by directing \qty{400}{\GeVc} protons extracted from the CERN SPS onto a beryllium target in spills of 4.8~s duration.
Beam kaons are tagged by a differential Cherenkov counter (KTAG) with a $70\,\text{ps}$ time resolution. The KTAG uses a \qty{5}{\metre} long gas volume as a radiator; Cherenkov photons are detected by 384~photomultiplier tubes grouped into eight sectors. The volume was filled with ${\rm N}_{2}$ at \qty{1.75}{\Bar} up to 2022 and $\rm{H}_2$ at \qty{3.85}{\Bar} afterwards~\cite{CedarH}. Beam particles are detected by a spectrometer (GTK) consisting of four silicon-pixel detector stations, with \qtyproduct{300x300}{\micro\metre} pixels arranged in \qtyproduct{60x27}{\milli\metre} matrices,
and two pairs of dipole magnets forming an achromat. The GTK provides momentum, direction, and time resolutions of \qty{0.15}{\GeVc}, \qty{16}{\micro\radian}, and \qty{100}{\pico\second}, respectively.
The last station (GTK3) is preceded by a \qty{1.2}{\metre} thick steel collimator (COL)
with a central \qtyproduct{76x40}{\milli\metre} bore for the beam, and a dipole magnet (TRIM5) providing a \qty{90}{\MeVc} horizontal momentum kick.
A set of veto detectors (CHANTI, VC, ANTI0) can be used to suppress upstream $K^+$ decays and inelastic interactions of beam particles. 
The beam is delivered into a vacuum tank evacuated to a pressure of \qty{1e-6}{\milli\Bar}, which contains a 75~m long fiducial volume (FV) starting 2.6~m downstream of GTK3.

The momenta of charged particles produced in $K^+$ decays are measured by a magnetic spectrometer (STRAW) located in the vacuum tank downstream of the FV. The spectrometer consists of four tracking chambers made of \qty{9.8}{\milli\metre} diameter straw tubes and a dipole magnet (M) placed between the second and third chambers that provides a horizontal momentum kick of \qty{270}{\MeVc} in a direction opposite to that produced by TRIM5. The momentum resolution is $\sigma_p/p = (0.30\oplus 0.005\cdot p)\%$, with $p$ expressed in \unit{\GeVc}.

A ring-imaging Cherenkov detector (RICH) consisting of a $17.5\,\text{m}$ long vessel filled with neon at atmospheric pressure 
provides charged particle identification, time measurements with a typical resolution of \qty{70}{\pico\second}, and the trigger time. 
Two scintillator hodoscopes (CHOD), which include a matrix of tiles and two planes of slabs arranged in four quadrants, provide trigger signals and time measurements with \qty{200}{\pico\second} precision.

A quasi-homogeneous liquid-krypton (LKr) electromagnetic calorimeter is used for particle identification and photon detection. 
The calorimeter is $27\,\rm{X_0}$ in depth, has an active volume of 7~m$^3$ segmented in the transverse direction into 13248 projective cells of $2\times 2$~cm$^2$ size, and provides energy resolution $\sigma_E/E=(4.8/\sqrt{E}\oplus11/E\oplus0.9)\%$, with $E$ expressed in GeV.
To achieve hermetic acceptance for photons emitted in $K^+$ decays in the FV at angles up to 50~mrad from the beam axis, the LKr calorimeter is complemented by ring-shaped lead-glass detectors (LAV) installed in 12~positions inside and downstream of the vacuum tank, and two lead/scintillator sampling calorimeters (IRC, SAC) located close to the beam axis. 
An iron/scintillator sampling hadronic calorimeter formed of two modules (MUV1,2) and a muon detector (MUV3) consisting of 148~scintillator tiles located behind an 80~cm thick iron wall are used for particle identification.

%% file: DataSample.tex
\section{Trigger and data sample}
\label{sec:TrigData}

A two-stage trigger system is employed, comprising low-level hardware (L0) and high-level software (L1) components~\cite{Trigger}. The data sample used in this analysis is collected with the di-muon multi-track (2$\mu$MT) trigger line. The L0 component requires the presence of a minimum number of in-time signals in the RICH (two in 2017--2018 and eight afterwards), signals in diagonally opposite CHOD quadrants (QX), and at least two signals in outer MUV3 tiles (i.e., tiles not adjacent to the beam pipe). A coincidence of three signals in CHOD tiles (H3) has additionally been required since 2021. The L1 algorithm requires signals in coincidence in at least five KTAG sectors and reconstruction of a negatively-charged STRAW track. Since 2021, the STRAW track has been required to be geometrically compatible with originating from a beam $K^+$ decay and to have momentum below \qty{65}{\GeVc}. The 2$\mu$MT trigger line was downscaled at L0 by a factor of 2 until mid-2023, and not downscaled afterwards.

Two minimum bias (MB) trigger lines and the multi-track (MT) line are used to measure the L0 trigger and reconstruction efficiencies.  
The MB lines require at least one charged particle at L0 and no conditions at L1. 
The MT line involves the same conditions as the 2$\mu$MT line except for the MUV3 requirement.

The data sample is obtained from $3.0\times 10^6$ SPS spills recorded in 2017--2025. In the 2017--2018 period (denoted Run1 below), the typical beam intensity was gradually increased from \num{1.5e+12} to \num{2.2e+12} protons per spill. 
From 2021 until the first half of 2023 (denoted Run2A below), the beam intensity was set to about \num{3.0e+12} protons per spill. The remaining data (denoted Run2B below) was collected at a typical intensity of \num{2.2e+12} protons per spill.

Monte Carlo (MC) simulations of particle interactions and detector response are performed using a software package based on the \geant toolkit~\cite{Geant4}.
Three sets of MC samples are used in the analysis, reproducing the detector configuration of each dataset (Run1, Run2A and Run2B), emulating the relevant trigger conditions, and simulating accidental activity rates to match the instantaneous beam intensity distribution of the data.

%% file: EventSelections.tex
\section{Event selection}

\begin{figure}[t!]
\captionsetup[subfigure]{aboveskip=-1pt,belowskip=-2pt}
\centering
\begin{subfigure}{0.5\textwidth}
\includegraphics[width=\textwidth]{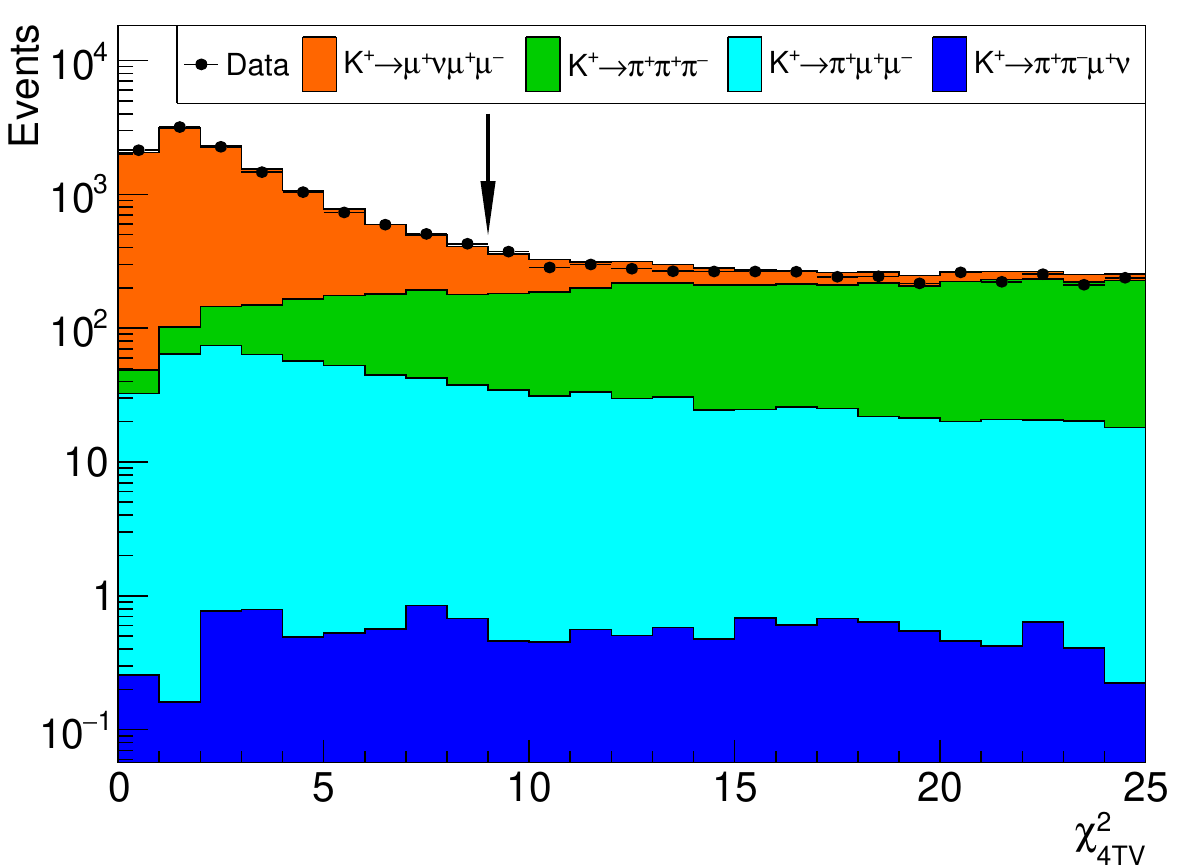}
\caption{}
\label{fig:chi2}
\end{subfigure}%
\begin{subfigure}{0.5\textwidth}
\includegraphics[width=\textwidth]{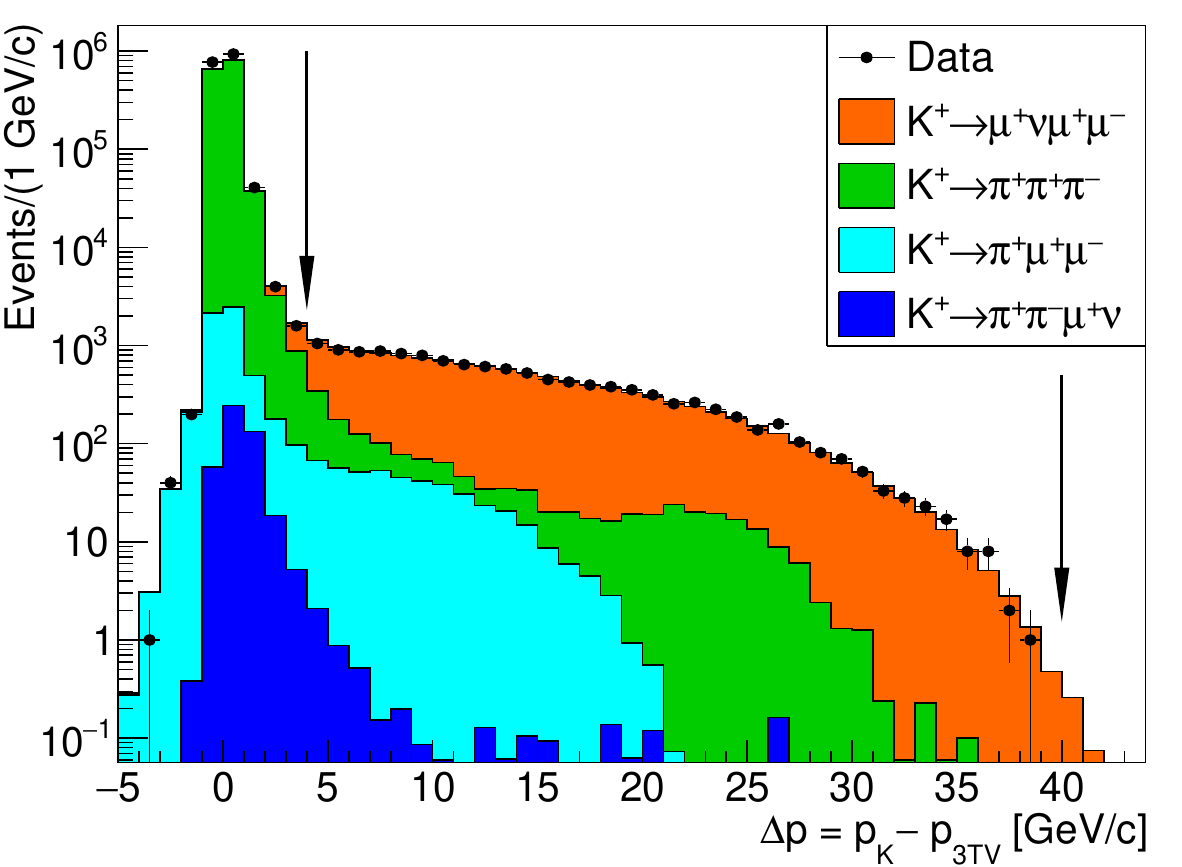}
\caption{}
\label{fig:dP}
\end{subfigure}
\figvspace
\caption{Distributions of four-track vertex $\chi^2_{\rm 4TV}$ (a) and $\Delta p$ (b) for data and simulated events satisfying the \Kmnmm selection criteria.
Selection conditions are indicated by arrows.}
\label{fig:chi2dP}
\end{figure}

The \Kpimm decay, collected with the same trigger line as the \Kmnmm signal, is used as the normalisation channel. Similarities between the signal and normalisation channels allow for significantly overlapping selections, which leads to partial cancellation of the
effects of detector and trigger inefficiencies. 
The following conditions are applied to select both \Kmnmm and \Kpimm candidates. 
\begin{itemize}
\item Three-track vertices are reconstructed using a least-squares fitting method~\cite{BFR_LSF} to evaluate the geometric compatibility of STRAW tracks originating from a single point. 
The vertex time is obtained from a weighted average of the CHOD signals associated with the tracks, with the weights reflecting the time resolutions of the two hodoscopes.   
The event must contain exactly one three-track vertex with a total track charge of $+1$, longitudinal position at least \qty{5}{\metre} downstream of the FV entrance, distance from the beam axis below \qty{50}{\milli\metre}, and time within \qty{6}{\nano\second} of the trigger time. The beam axis is monitored with fully reconstructed and kinematically selected $K^+\to\pi^+\pi^+\pi^-$ decays (denoted \Ktpi below).
\item Each of the vertex tracks must be within the geometric acceptance of the STRAW chambers, CHOD, LKr and MUV3 detectors, not intercept the last LAV station, and have an associated CHOD signal. 
The track momenta, $p_{\rm track}$, must be in the \qtyrange{10}{60}{\GeVc} range, the angles between each track and the beam axis must be below \qty{9}{\milli\radian},
and the tracks must be associated with CHOD signals within \qty{12}{\nano\second} of the vertex time.
\item The track positions extrapolated to the first STRAW chamber and LKr front plane must be separated by at least $15$ and $200$ \unit{\milli\metre}, respectively.

\item Among the CHOD signals associated with the vertex tracks, there must be at least one pair of signals within \qty{5}{\nano\second} of the trigger time from diagonally opposite CHOD quadrants, which replicates the L0 trigger condition. 
\item A KTAG kaon candidate with signals in at least five sectors must be present within \qty{6}{\nano\second} of both the vertex and trigger times, replicating the L1 trigger condition and defining the kaon reference time. 
\item Beam particle tracks reconstructed in the GTK
within \qty{1}{\nano\second} of the  kaon reference time are considered to form a four-track vertex together with the STRAW tracks of the three-track vertex. 
The GTK track with the best geometric compatibility, defined by the $\chi^2_{\rm 4TV}$ output of the least-squares fitting method, is selected. 
Pion decays in flight upstream of the second STRAW chamber in \Ktpi and \Kpimm events lead to a broader $\chi^2_{\rm 4TV}$ distribution than for signal events with a correctly reconstructed $K^+$ decay vertex, as shown in Figure~\ref{fig:chi2}.
\linebreak
A requirement $\chi^2_{\rm 4TV}<9$ is imposed to optimise signal sensitivity.

\item Muons are identified by the presence of a geometrically associated signal in an outer MUV3 tile within \qty{6}{\nano\second} of the vertex and trigger times. 
If the track is associated with an LKr energy deposit ($E_{\rm LKr}$), it is required that \Ep $<0.2$.
\newpage
\item Pions are identified by the absence of a geometrically associated MUV3 signal within \qty{10}{\nano\second} of the vertex time. If the track is associated with an LKr energy deposit, it is required that \Ep $<0.9$ to remove electron contamination. 
For simulated samples, the energy deposit in the LKr from pion interactions is emulated using spectra obtained from a data sample of \Ktpi decays selected kinematically.
\end{itemize}

\noindent
The following conditions are applied to select $K_{\pi\mu\mu}$ normalisation candidates.
\begin{itemize}
\item If the two muon candidates each have a single in-time outer MUV3 tile association, the MUV3 signals must originate from different tiles.
\item To suppress background from $K^+$ decays upstream of the FV, the extrapolated $\pi^+$ track position at the COL plane must be more than 40~mm from the beam axis in the horizontal plane or 25~mm in
the vertical plane.
\item The momentum of the three-track system, $\vec p_{\rm 3TV}$, must be compatible with that of the kaon track, $\vec p_{\rm K}$, reconstructed with the GTK. In particular, the momentum deficit $\Delta p = p_{\rm K}-p_{\rm 3TV}$ must satisfy the condition $|\Delta p|<$ \qty{2.5}{\GeVc}, and the transverse component of $\vec p_{\rm 3TV}$ with respect to $\vec p_{\rm K}$ must satisfy the condition $p_T<\qty{30}{\MeVc}$.
\item 
The mass of the $\pi^+\mu^+\mu^-$ system must satisfy $|m_{\pi\mu\mu}-m_{K^+}|<$ \qty{8}{\MeVcs}, where $m_{K^+}$ is the nominal $K^+$ mass~\cite{PDG}. The resolution on $m_{\pi\mu\mu}$ is about \qty{1.1}{\MeVcs}.
\end{itemize}
%
%
\noindent The following conditions are applied to select \Kmnmm signal candidates.
\begin{itemize}
\item For each track with a single in-time outer MUV3 tile association, the MUV3 signal must not be associated with any other vertex track.
\item To account for the final-state neutrino, $\Delta p$ must be in the range \qtyrange{4}{40}{\GeVc} (Figure~\ref{fig:dP}), while $p_T$ must be in the range \qtyrange{0}{140}{\MeVc}. 
The minimal $\Delta p$ and $p_T$ values are optimised for signal sensitivity, while the maximal values correspond to the kinematic endpoints.
\item The squared missing mass of the $\mu^+\mu^+\mu^-$ system with respect to the reconstructed kaon four-momentum, $m^2_{\rm miss} = (P_K - P_{\mu^+_1}-P_{\mu^+_2} - P_{\mu^-})^2$, must satisfy $|m^2_{\rm miss}|<\;$\qty{900}{\MeVscf}. The resolution on this quantity is about \qty{330}{\MeVscf}.
\end{itemize}

%% file: NormSigSamples.tex
\vspace{-2mm}
\section{Normalisation and signal samples}

\begin{figure}[t]
\captionsetup[subfigure]{aboveskip=-1pt,belowskip=-1pt}
\centering
\begin{subfigure}{0.5\textwidth}
\includegraphics[width=\textwidth]{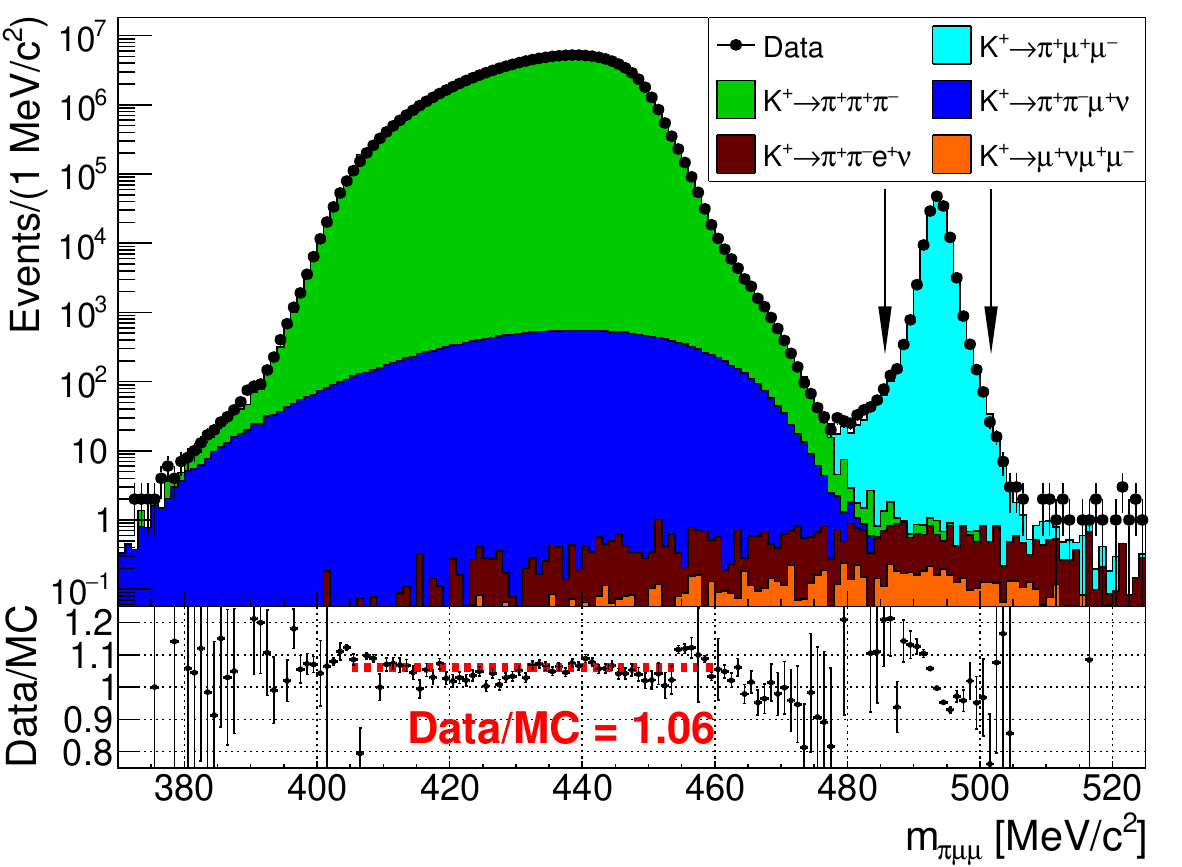}
\caption{}
\label{fig:Mpimm}
\end{subfigure}%
\begin{subfigure}{0.5\textwidth}
\includegraphics[width=\textwidth]{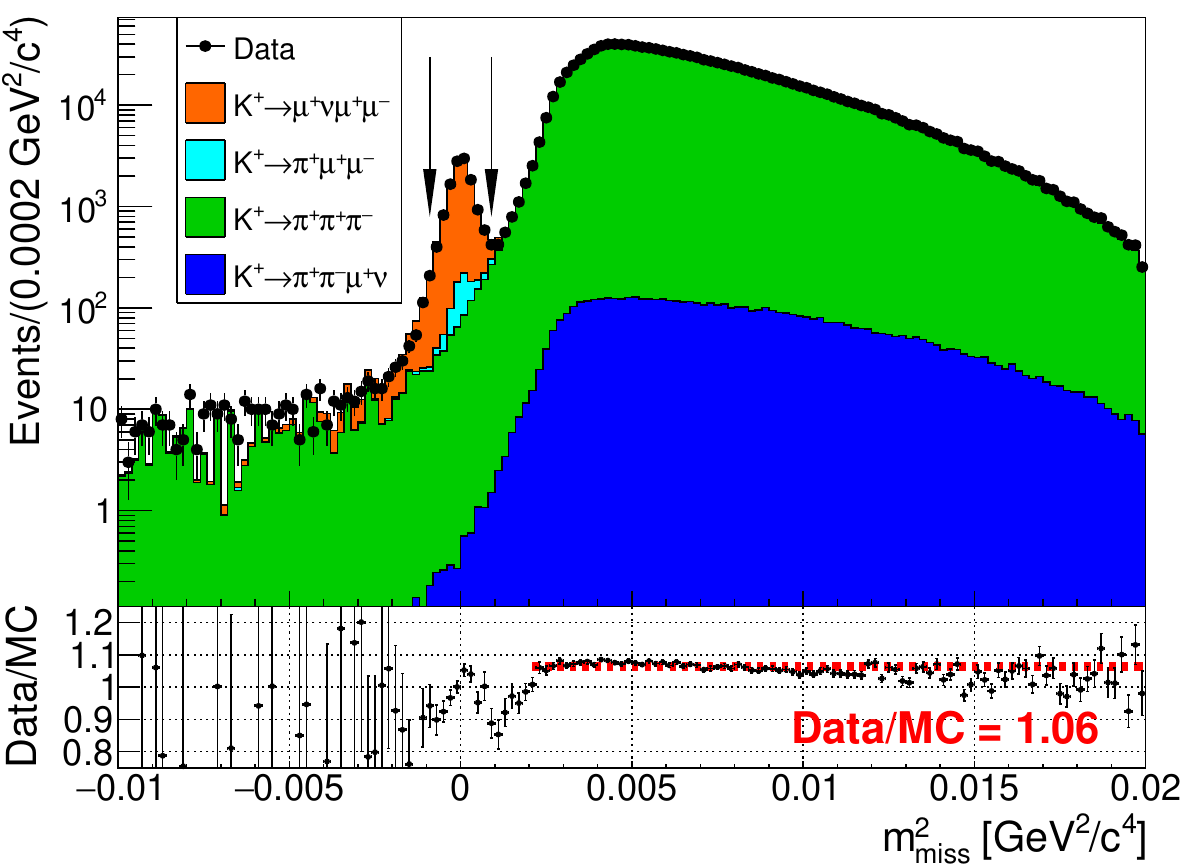}
\caption{}
\label{fig:M2miss}
\end{subfigure}
\figvspace
\caption{Distributions of  $m_{\pi\mu\mu}$ (a) and $m^2_{\rm miss}$ (b) for data and simulated events satisfying the \Kpimm and \Kmnmm selection criteria, respectively, and data/MC ratios. Signal regions are indicated by arrows. Dashed red lines in the ratio plots are the results of fits to a constant in the control mass regions dominated by \Ktpi decays.}
\label{fig:FinalObs}
\end{figure}

Reconstructed $m_{\pi\mu\mu}$ distributions for data and simulated events satisfying the
\Kpimm selection criteria, including a control mass region \qtyrange{405}{460}{\MeVcs} dominated by \Ktpi decays, are shown in Figure~\ref{fig:Mpimm}. 
Although the measurement of the \Kmnmm branching ratio is normalised to the \Kpimm branching ratio (\Bpimm), the effective number of $K^+$ decays in the FV is used to obtain some of the background estimates.
This quantity is computed for each of the Run1, Run2A and Run2B datasets as
\begin{equation}
N_K = N_{\pi\mu\mu} / (A_{\pi\mu\mu} \times \mathcal{B}_{\pi\mu\mu}), 
\end{equation}

\noindent where $N_{\pi\mu\mu}$ is the number of \Kpimm candidates in a dataset, $A_{\pi\mu\mu}$ is the acceptance of the normalisation selection computed with simulations, and $\mathcal{B}_{\pi\mu\mu} = (9.15 \pm 0.08)\times 10^{-8}$ is the branching ratio as measured by NA62 using the Run1 dataset~\cite{PiMM}. Residual background in the \Kpimm sample at the $10^{-4}$ level is neglected. The values of $N_{\pi\mu\mu}$, $A_{\pi\mu\mu}$, and $N_K$ are summarised  in Table~\ref{tab:Norm}. The total effective number of $K^+$ decays in the FV is 
\begin{equation}\label{eq:NKres}
N_K = (2.168 \pm 0.006\substat \pm 0.019\subext)\times 10^{13},
\end{equation}
\noindent where the statistical uncertainty is dominated by the \Kpimm sample size, and the external uncertainty is due to the precision of the value used for \Bpimm.


\renewcommand{\arraystretch}{1.2}
\begin{table}[t!]
\centering
\begin{tabular}{l | r@{}c@{}l | r@{}c@{}l | r@{}c@{}l | r@{}c@{}l}
\hline
Quantity & \multicolumn{3}{c|}{Run1} & \multicolumn{3}{c|}{Run2A} & \multicolumn{3}{c|}{Run2B} & 
\multicolumn{3}{c}{Total}\\
\hline
$N_{\pi\mu\mu}$ & \multicolumn{3}{c|}{23120} & \multicolumn{3}{c|}{23254} & \multicolumn{3}{c|}{95261} & \multicolumn{3}{c}{141635} \\
$A_{\pi\mu\mu}\; [\%]$ & 7.088 & $\;\pm\;$ & 0.008 & 6.856 & $\;\pm\;$ & 0.008 & 7.224 & $\;\pm\;$ & 0.008 & 7.138 & $\;\pm\;$ & 0.005 \\
$N_{K}\; [10^{12}]$ & 3.565 & $\;\pm\;$ & 0.024 & 3.707 & $\;\pm\;$ & 0.025 & 14.413 & $\;\pm\;$ & 0.049 & 21.68 & $\;\pm\;$ & 0.06 \\
$N_{\mu\nu\mu\mu}$ & \multicolumn{3}{c|}{2041} & \multicolumn{3}{c|}{2033} & \multicolumn{3}{c|}{8264} & \multicolumn{3}{c}{12338}\\
$A_{\mu\nu\mu\mu}$ [\%] & 3.896 & $\;\pm\;$ & 0.007 & 3.753 &$\;\pm\;$& 0.006 & 3.966 &$\;\pm\;$ & 0.006 & 3.918 &$\;\pm\;$& 0.004\\
$N_B$ & 194 & $\;\pm\;$ & 5 & 232 & $\;\pm\;$ & 6 & 905 & $\;\pm\;$ & 17 & 1331 & $\;\pm\;$ & 18 \\
\hline
\end{tabular}
\caption{Numbers of \Kpimm and \Kmnmm candidates selected in the data, acceptances of the \Kpimm ($A_{\pi\mu\mu}$) and \Kmnmm ($A_{\mu\nu\mu\mu}$) selections, effective numbers of $K^+$ decays in the FV and background estimates ($N_B$) for each dataset. The total acceptance values are $N_K$-weighted averages over the datasets. 
All uncertainties quoted are of statistical origin.}
\label{tab:Norm}
\end{table}


Reconstructed $m^2_{\rm miss}$ distributions for data and simulated events satisfying the \Kmnmm selection criteria, including a control mass region \qtyrange{0.002}{0.02}{\GeVscf} dominated by \Ktpi decays, are shown in Figure~\ref{fig:M2miss}. The numbers of \Kmnmm candidates, $N_{\mu\nu\mu\mu}$, are given in Table~\ref{tab:Norm}.
\vspace{-2mm}

%% file: SignalModel.tex
\section{Signal model and acceptance}
\label{sec:Signal}

The \kLnLL decays proceed through the $K^+\to\ell^+\nu\gamma^*$ process, with the structure-dependent contributions parametrised by four form factors. The decay rates are dominated by a single axial form factor, $H_1$~\cite{LatticeBR}.
In contrast to the next-to-leading order $\chi{\rm PT}$ description~\cite{Bijnens}, the lattice QCD calculation~\cite{LatticeFF} gives a significant dependence of $H_1$ on the momentum transfer, $q^2 = (P_K- P_{\gamma^*})^2$.

\newpage

\begin{figure}[t]
\captionsetup[subfigure]{aboveskip=-1pt,belowskip=-1pt}
\centering
\begin{subfigure}{0.5\textwidth}
\includegraphics[width=\textwidth]{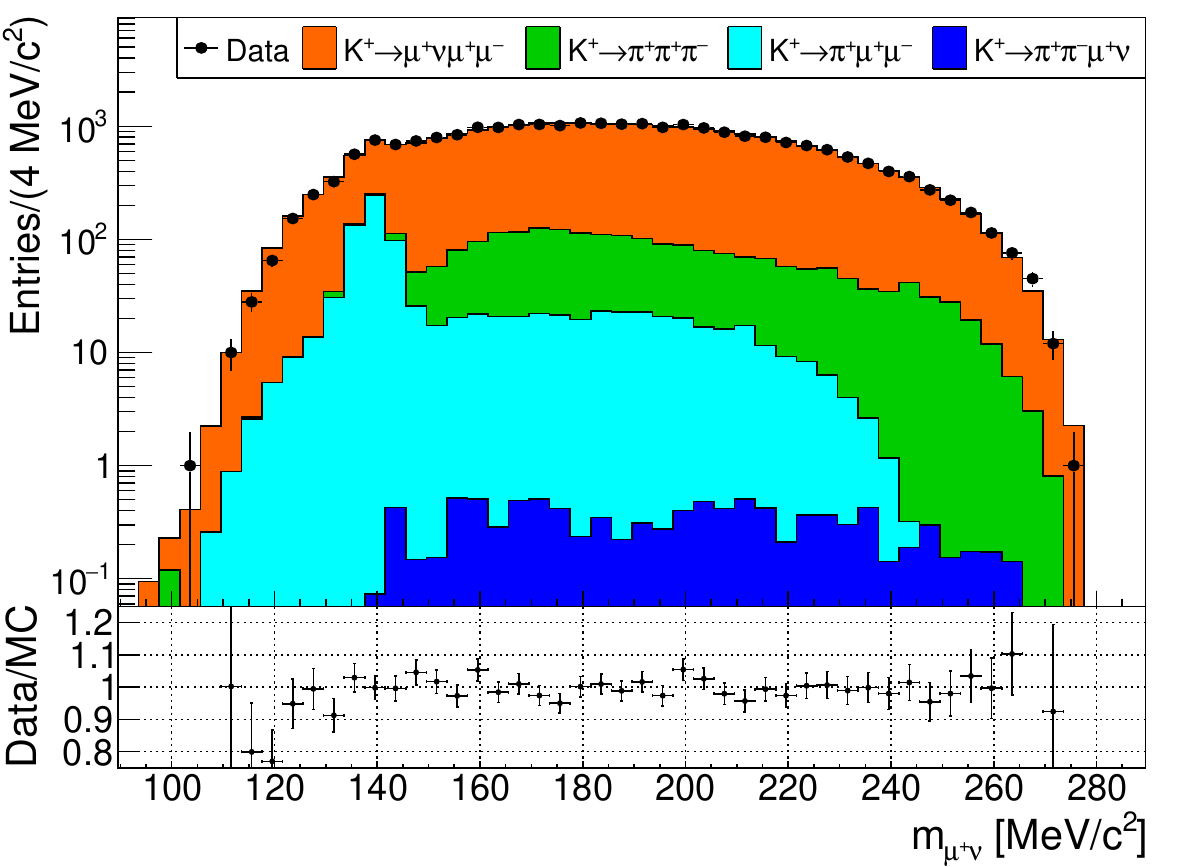}
\caption{}
\label{fig:Mmunu}
\end{subfigure}%
\begin{subfigure}{0.5\textwidth}
\includegraphics[width=\textwidth]{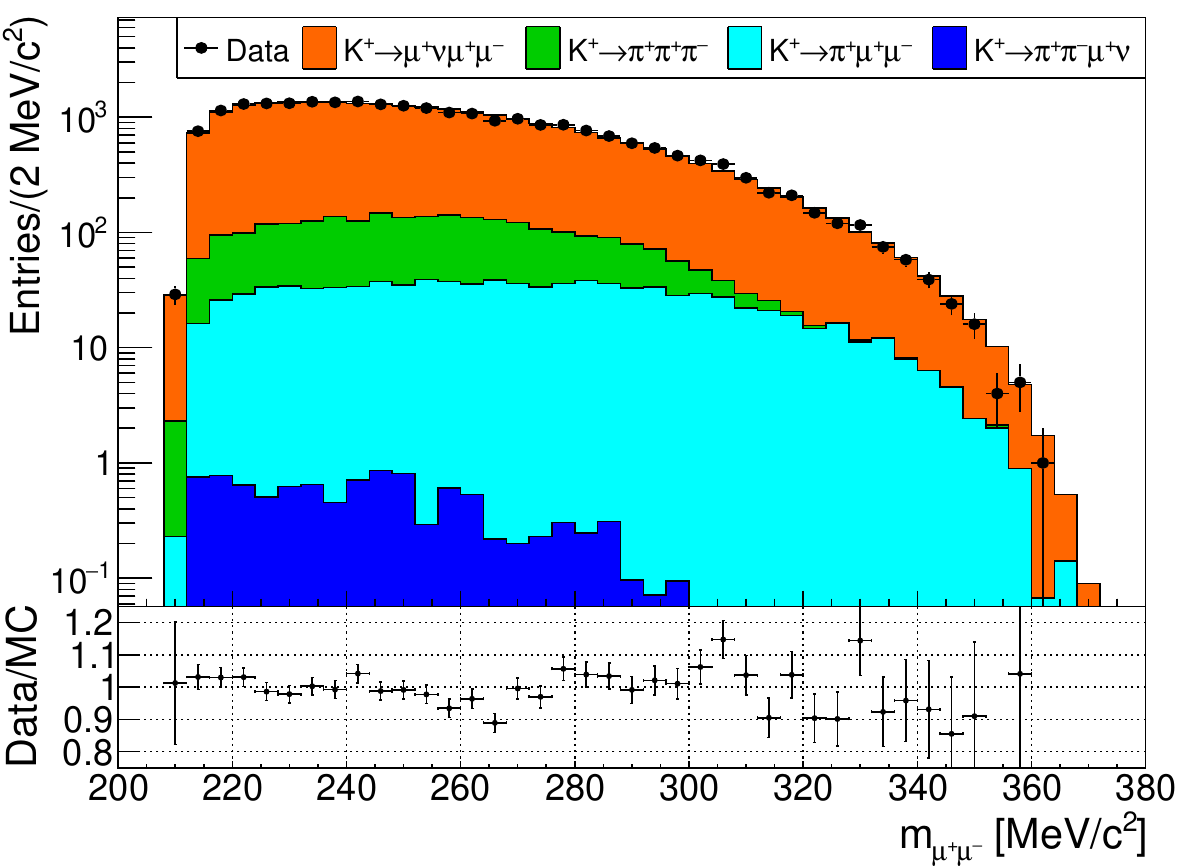}
\caption{}
\label{fig:Mmumu}
\end{subfigure}
\figvspace
\caption{Distributions of $\mu^+\nu$ (a) and $\mu^+\mu^-$ (b) masses for data and simulated events satisfying the \Kmnmm selection criteria, and data/MC ratios.}
\label{fig:MmmMmnu}
\end{figure}

The signal selection acceptances, $A_{\mu\nu\mu\mu}$, are evaluated with simulations using both the lattice QCD and $\chi$PT form factors. The results obtained with the form factors from lattice QCD, with their MC statistical uncertainties, are shown in Table~\ref{tab:Norm}. The acceptance values obtained with the two models are compatible within these statistical uncertainties. Therefore, the systematic uncertainty due to the form factor model is conservatively taken as the statistical uncertainty on the signal acceptance.   
The reconstructed $\mu^+\nu$ and $\mu^+\mu^-$ mass distributions, $m_{\mu^+\nu}$ and $m_{\mu^+\mu^-}$, are shown in Figure~\ref{fig:MmmMmnu}, with two entries per event due to the $\mu^+$ ambiguity. 

The \Kmnmm decay is simulated including $\mathcal{O}(\alpha)$ radiative corrections. 
One-loop virtual corrections and the emission of photons below \qty{0.1}{\MeV} in the $K^+$ rest frame enter as a multiplicative factor on the \Kmnmm differential rate; photons above that threshold are generated using the tree-level $K^+\!\to\!\mu^+\nu\mu^+\mu^-\gamma$ matrix element; the two components are combined in proportion to their rates so that the inclusive rate is independent of the energy threshold. 
The acceptance values obtained with and without radiative corrections are compatible within their statistical uncertainties.
In particular, real photon emission accounts for 1.4\% of the decays and gives rise to a tail in the $m^2_{\rm miss}$ distribution, which reduces the signal acceptance by 0.3\% in relative terms with a negligible uncertainty.

%% file: BackgroundModel.tex
\section{Background estimation}
\label{sec:Bkgd}

The background to the \Kmnmm decay arises from three-track kaon decays (\Ktpi, \Kpimm and $K^+\to\pi^+\pi^-\mu^+\nu$) via $\pi^\pm\to\mu^\pm\nu$ decays in flight and $\pi^\pm$ misidentification as $\mu^\pm$. 
The former mechanism may lead to vertex misreconstruction (for decays upstream of the second STRAW chamber), track misreconstruction (for decays in the STRAW spectrometer), and missing momentum in the final state. 
For a $\pi^\pm$ originating from a $K^+$ decay in the FV, the $\pi^\pm\to\mu^\pm\nu$ decay probability upstream of the MUV3 detector is ${\cal O}(10\%)$. 
The $\pi^\pm$ misidentification probability, evaluated using the \Ep spectrum of pions from a control $K_{3\pi}$ data sample and the measured MUV3 occupancy map, varies in the range 0.05\%--0.4\% depending on momentum and impact position in the MUV3 plane. Background from kaon decays with a final-state $e^\pm$, such as $K^+\to\pi^+\pi^-e^+\nu$, is negligible, as the probability of $e^\pm$ misidentification as $\mu^\pm$ is $\mathcal{O}(10^{-7})$.

Backgrounds are evaluated using MC simulations that include radiative photons for the \Ktpi and \Kpimm decays. 
Due to vertex misreconstruction in the pion decay case, background from kaon decays both in and upstream of the FV is taken into account. All significant contributions to the background are found to involve at most one misidentified pion. To produce \Ktpi and $K^+\to\pi^+\pi^-\mu^+\nu$ MC samples equivalent to $\mathcal{O}(10^{13})$ kaon decays, dedicated fast simulations are employed: simulated pion lifetimes are restricted to ensure decays within the detector, and a simplified calorimeter and MUV3 response model tuned to the data is used. The \Kpimm background is evaluated with standard simulations.

Background estimates obtained from simulations using the $N_K$ values and the known branching ratios are listed for each dataset in Table~\ref{tab:Norm}, and for each source in Table~\ref{tab:Bkgd}. 
The background to signal ratios vary among the datasets within 10\%, largely due to the differences in instantaneous beam intensity.
The dominant background source is the \Ktpi decay followed by three pion decays in flight, where \qty{99}{\percent} of events involve at least one pion decay upstream of the STRAW spectrometer, while the second largest contribution is the \Kpimm decay followed by pion decay in flight. The latter produces a peak in the reconstructed $m_{\mu^+\nu}$ spectrum (Figure~\ref{fig:Mmunu}).

The data/MC ratios for the $m_{\pi\mu\mu}$ and $m^2_{\rm miss}$ spectra exhibit a $6\%$ deficit in the estimated background in the control mass regions dominated by \Ktpi decays (Figure~\ref{fig:FinalObs}) due to the simplified treatment of calorimeter and MUV3 response for fast simulations. Therefore, a 6\% relative systematic uncertainty is conservatively assigned to the estimated background to account for the accuracy of modelling, assuming that the \Kpimm component is modelled at least as precisely as the \Ktpi one. The total estimated background is
\begin{equation}
N_B = 1331\pm 18\substat \pm 80\subsyst \pm8\subext = 1331 \pm 82,
\end{equation}
where the statistical uncertainty is due to the limited simulated sample sizes, and the external uncertainty is dominated by that on the value used for \Bpimm.

\begin{table}[t!]
\centering
\begin{tabular}{l |  r@{}c@{}l |  r@{}c@{}l }
\hline
Background source & \multicolumn{3}{c|}{Branching ratio, $\mathcal{B}$} & \multicolumn{3}{c}{Contribution} \\
\hline
$K^+\to\pi^+\pi^+\pi^-$ (three $\pi^\pm$ decays in flight) & $(5.583\pm0.024)$ & $\times$ & $10^{-2}$~\cite{PDG} & 752 & $\;\pm\;$ & 9\\
$K^+\to\pi^+\pi^+\pi^-$ (two $\pi^\pm$ decays in flight) & $(5.583\pm0.024)$ & $\times$ & $10^{-2}$~\cite{PDG} & 111 & $\;\pm\;$ & 14\\
$K^+\to\pi^+\mu^+\mu^-$ & $(9.15 \pm 0.08)$ & $\,\times\,$ &$ 10^{-8}$~\cite{PiMM} & 463 & $\;\pm\;$ & 7\\
$K^+\to\pi^+\pi^-\mu^+\nu$ & $(4.5\pm0.2)$ & $\,\times\,$ &$10^{-6}$~\cite{NA482PiMMlnv} & 5& $\;\pm\;$ & 1\\
\hline
Total & \multicolumn{3}{c|}{} & 1331 & $\;\pm\;$ & 18 \\
\hline
\end{tabular}
\vspace{-1mm}
\caption{Sources of background to the \Kmnmm decay, their branching ratios used in the analysis, and background estimates with their MC statistical uncertainties.}
\label{tab:Bkgd}
\end{table}

%% file: BRwithSyst.tex
\boldmath
\section{Branching ratio measurement}
\label{sec:br}
\unboldmath

The branching ratio of the \kMnMMi decay, \Bmnmm, is measured by considering the three datasets (Run1, Run2A and Run2B) together as
\begin{equation}\label{eq:BR}
\BmnmmE = \frac{N_{\mu\nu\mu\mu} - N_B}{N_K\times A_{\mu\nu\mu\mu}} = \frac{N_{\mu\nu\mu\mu} - N_B}{N_{\pi\mu\mu}}\cdot
\frac{A_{\pi\mu\mu}}{A_{\mu\nu\mu\mu}}\cdot\BpimmE,
\end{equation}
with the values from the rightmost column of Table~\ref{tab:Norm} as inputs. In particular, $A_{\mu\nu\mu\mu}$ and $A_{\pi\mu\mu}$ are evaluated as $N_K$-weighted averages of the values for the individual datasets.
The systematic uncertainties are summarised in Table~\ref{tab:Error} and include contributions from the previously discussed signal (Section~\ref{sec:Signal}) and background (Section~\ref{sec:Bkgd}) modelling, as well as the limited MC sample sizes (Table~\ref{tab:Norm}). Further contributions originating from trigger efficiency, reconstruction, particle identification and beam intensity modelling are discussed below. 


\subsection*{Trigger efficiency}

The efficiencies of the RICH, QX, and H3 trigger conditions at L0 (Section~\ref{sec:TrigData}) are measured to be \qty{99.2}{\percent}, \qty{99.6}{\percent}, \qty{99.2}{\percent}, respectively, in the control mass region of the \Kpimm data sample collected with the MB trigger lines. The efficiency of the KTAG condition is measured to be \qty{99.9}{\percent} in the L1 autopass sample~\cite{Trigger}. These efficiencies largely cancel between \Kmnmm and \Kpimm samples. The systematic uncertainties on \Bmnmm due to simulation of these conditions, evaluated conservatively as the variation of the result when trigger emulation is disabled for all simulated samples, are found to be 0.2\% for the RICH condition and negligible for the other conditions.

The MUV3 trigger efficiency is different for the \Kmnmm and \Kpimm decay modes due to the different number of final-state muons. The efficiency is measured to be \qty{99.7}{\percent} (\qty{99.3}{\percent}) in the control mass regions of the \Kmnmm (\Kpimm) data samples collected with the MT trigger line, and decreases with instantaneous beam intensity for the \Kpimm sample due to dead-time effects. The effect of MUV3 trigger emulation on the \Bmnmm measurement is $-0.6\%$ relative. The corresponding systematic uncertainty is found to be 0.3\% by replacing MUV3 trigger emulation with a simplified treatment involving beam-intensity dependent weights applied on an event-by-event basis to the simulated \Kpimm sample.

The STRAW trigger efficiency, measured in the \Kpimm control mass region with the L1 autopass sample, improves from \qty{94.7}{\percent} in Run1 to \qty{95.5}{\percent} in Run2A and \qty{96.6}{\percent} in Run2B. The efficiency varies with the $\mu^-$ momentum within $\mathcal{O}(1\%)$, and therefore only cancels partially between the \Kmnmm and \Kpimm samples. The effect of STRAW trigger emulation on the \Bmnmm measurement is $+0.3\%$ relative. The corresponding systematic uncertainty is found to be 0.2\% by replacing STRAW trigger emulation with a simplified treatment: weights equal to the efficiencies measured with the data, depending on $\mu^-$ momentum, are assigned to each simulated event.


\subsection*{Reconstruction and particle identification}

The systematic uncertainty due to the STRAW reconstruction efficiency is estimated following the method developed for the \Kpimm analysis~\cite{PiMM}. Samples of \Ktpi events, selected by requiring the presence of a vertex composed of a GTK track and two pion tracks, are used to measure the reconstruction efficiency for the third pion track. The measured reconstruction efficiencies for \Ktpi events in data and simulations are \qty{86}{\percent} and \qty{85}{\percent}, respectively, and agree within \qty{2}{\percent} in all datasets. The observed differences between data and simulations as functions of track momentum and the number of signals in the first two STRAW chambers are used to evaluate the systematic effect on \Bmnmm, which is found to be at the \qty{0.1}{\percent} level.

\newpage

The efficiency of the $\pi^+$ identification condition \Ep$<0.9$, used to suppress $K^+\to\pi^+\pi^-e^+\nu$ background in the \Kpimm selection, is measured in the control mass region of the \Kpimm data sample to be \qty{99.2}{\percent} for all datasets. Simulations are tuned to the data using pion \Ep spectra measured from a \Ktpi data sample. 
As a result, pion identification efficiencies for \Kpimm data and simulations are brought to agreement within \qty{0.1}{\percent}, which is considered as the systematic uncertainty on \Bmnmm. The efficiency of the \Ep$<0.2$ requirement used for $\mu^\pm$ identification is measured with a control $K^+\to\mu^+\nu$ sample to vary in the \qtyrange{99.5}{99.8}{\percent} range depending on momentum, and agrees between data and simulations within $10^{-4}$.

The MUV3 efficiency is measured with $K^+\to\mu^+\nu$ data and simulated samples. 
The mean efficiency for data is \qty{99.8}{\percent}, decreasing by \qty{0.1}{\percent} over the data-taking period. 
Simulations are consistent with data within \qty{0.05}{\percent} in each dataset. 
The systematic effect on the result is negligible.


\subsection*{Beam intensity}

The signal and normalisation acceptances are affected by the dependence of multiple-vertex rejection and PID efficiency on instantaneous beam intensity. The reconstructed beam intensity spectra, measured for each dataset by counting out-of-time GTK signals, are converted into intensity templates used for simulations. As a result, the mean reconstructed intensity values for data and simulated samples agree to within 4\%. To correct for the residual difference, weights are assigned to simulated samples on an event-by-event basis. The systematic uncertainty on \Bmnmm, evaluated conservatively by modifying the weights so as to vary the mean intensity in the simulated samples within \qty{\pm10}{\percent}, is found to be 0.1\%.


\subsection*{Results and discussion}

The uncertainties in the \Bmnmm measurement are summarised in Table~\ref{tab:Error}.
A significant external uncertainty originates from the uncertainty in the input parameter \Bpimm, which enters Eq.~(\ref{eq:BR}) via normalisation ($N_K$) and background subtraction ($N_B$).
This uncertainty largely cancels in ratio of signal and normalisation decay branching ratios, measured to be
\begin{equation}
\frac{\BmnmmE}{\BpimmE} = 0.1416 \pm 0.0015\substat \pm 0.0012\subsyst \pm 0.0001\subext ,
\end{equation}
where the residual external uncertainty is due to \Bpimm affecting the background estimate.

\begin{figure}[h!]
\centering
\includegraphics[width=0.7\linewidth]{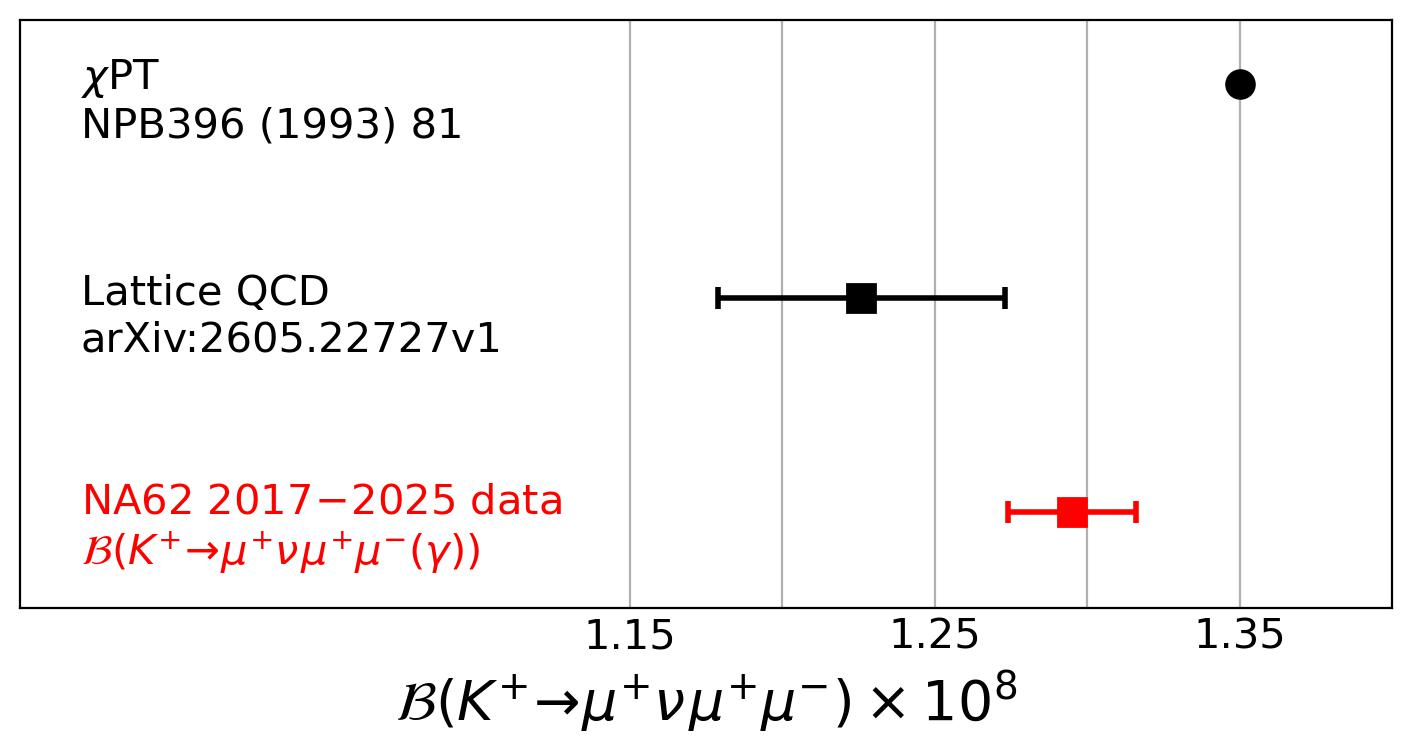}
\vspace{-3mm}
\caption{The measured \Kmnmm branching ratio, including the \kMnMMg component, compared to theory expectations from  $\chi$PT~\cite{Bijnens} and lattice QCD~\cite{LatticeBR}, which neglect radiative corrections and isospin breaking. The uncertainty in the $\chi$PT prediction is not published.}
\label{fig:BRcomp}
\end{figure}

The signal branching ratio is measured to be 
\begin{equation}\label{eq:Res}
\BmnmmE = (1.295 \pm 0.014\substat \pm 0.011\subsyst \pm 0.012\subext)\times 10^{-8} = (1.295 \pm 0.021)\times 10^{-8}.
\end{equation}
This result, which accounts for the \kMnMMg process, is compared in Figure~\ref{fig:BRcomp} to the theory expectations from $\chi$PT~\cite{Bijnens} and lattice QCD~\cite{LatticeBR}, which neglect radiative corrections and isospin breaking. The measurement agrees to 1.3$\sigma$ with the latter prediction, while the uncertainty on the former is not published.

The dependence of \Bmnmm on the value used for \Bpimm in Eq.~(\ref{eq:Res}) is
\begin{equation}
\label{eq:Sens}
\frac{\delta \BmnmmE}{\BmnmmE} ~/~ 
\frac{\delta \BpimmE}{\BpimmE} = 1.077,
\end{equation}
and differs from unity due to the effect of the value of \Bpimm on the background estimate. This relation should be used to recompute the central value of \Bmnmm and its external uncertainty for any alternative input value for \Bpimm.


\begin{table}[h!]
\centering
\vspace{4mm}
\begin{tabular}{l|c|c}
\hline
Source & $\delta \mathcal{B}_{\mu\nu\mu\mu}$ $[10^{-8}]$ & $\delta \mathcal{B}_{\mu\nu\mu\mu}/\mathcal{B}_{\mu\nu\mu\mu}$ $[\%]$ \\
\hline
\hline
Data statistical (signal) & 0.013 & 1.00\\%
Data statistical (normalisation) & 0.004 & 0.31\\%
\hline
\textbf{Total statistical} & \textbf{0.014} & \textbf{1.08}\\%
\hline
\hline
Signal modelling & 0.001 & 0.08\\%
Background modelling & 0.009 & 0.70\\%
Limited simulated sample sizes & 0.002 & 0.15\\%
Trigger efficiency & 0.005 & 0.39\\
Reconstruction and PID & 0.002 & 0.15 \\%
Beam intensity & 0.001 & 0.08\\%
\hline
\textbf{Total systematic} & \textbf{0.011} & \textbf{0.85}\\%
\hline
\hline
\Kpimm branching ratio, \Bpimm & 0.012 & 0.93\\%
\hline
\textbf{Total external} & \textbf{0.012} & \textbf{0.93}\\%
\hline
\end{tabular}
\caption{Uncertainty budget in the \Bmnmm measurement.}
\label{tab:Error}
\end{table}

\newpage

%% file: kMnXstudy.tex
\boldmath
\section{Search for the \kMnXXMM decay chain}
\unboldmath

The $m_{\mu^+\mu^-}$ spectrum observed in data (Figure~\ref{fig:Mmumu}), with two entries per event, has been analysed to perform a peak search for a particle $X$ in the decay chain \kMnXXMM in 325~mass hypotheses ($m_X$) in the range \qtyrange{215}{347.4}{\MeVcs}. 
The distance between adjacent $m_X$ hypotheses is equal to the $m_{\mu^+\mu^-}$ resolution ($\sigma_m$) obtained from simulations, which increases from \qty{0.05}{\MeVcs} to \qty{1.0}{\MeVcs} over the search range.

\begin{figure}[p]
\vspace{-1mm}
\captionsetup[subfigure]{aboveskip=-1.5pt,belowskip=-1.5pt}
\centering
\begin{subfigure}{0.5\textwidth}
\includegraphics[width=0.96\textwidth]{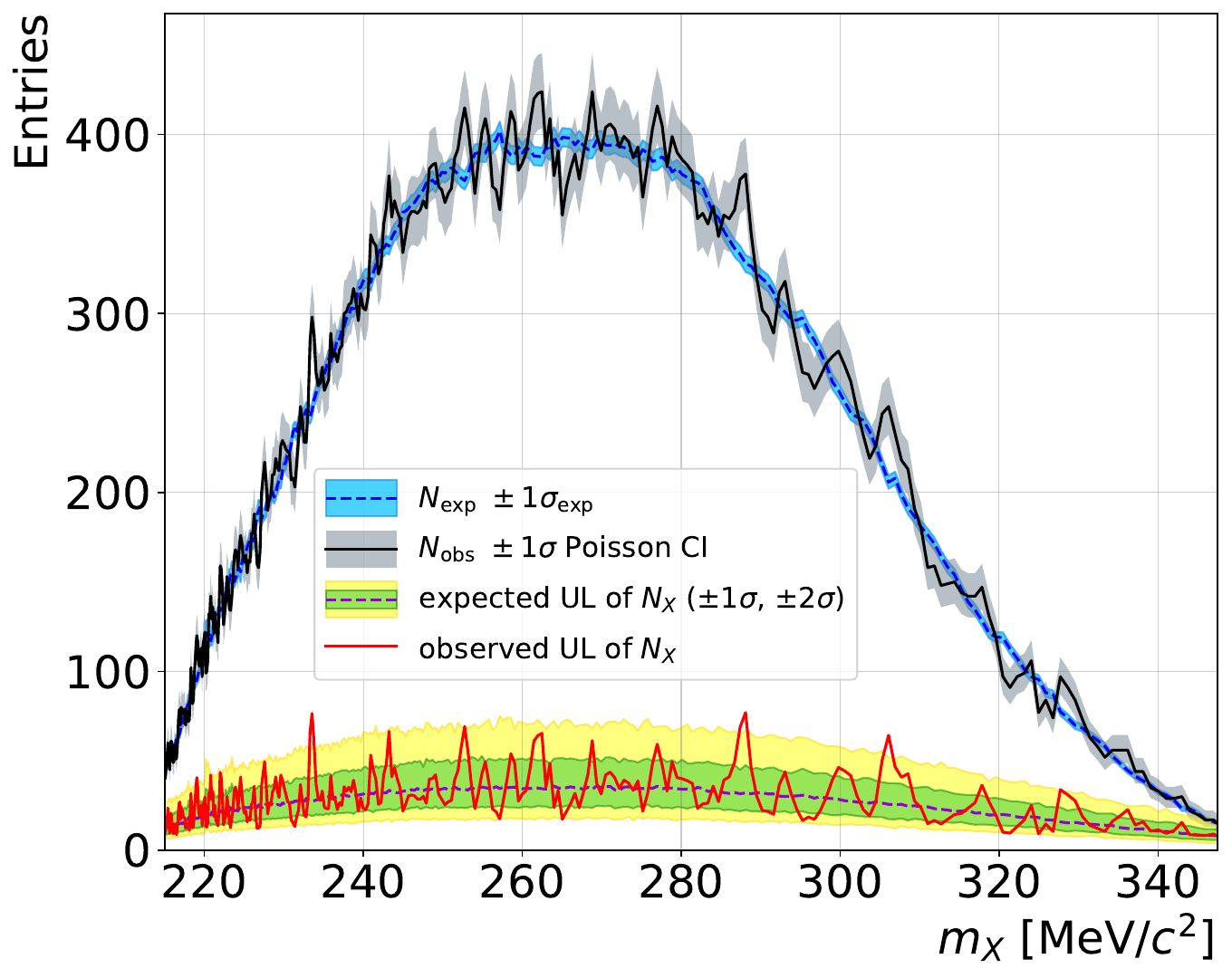}
\caption{}
\label{fig:kMnX_ExpObsUL}
\end{subfigure}%
\begin{subfigure}{0.5\textwidth}
\includegraphics[width=0.96\textwidth]{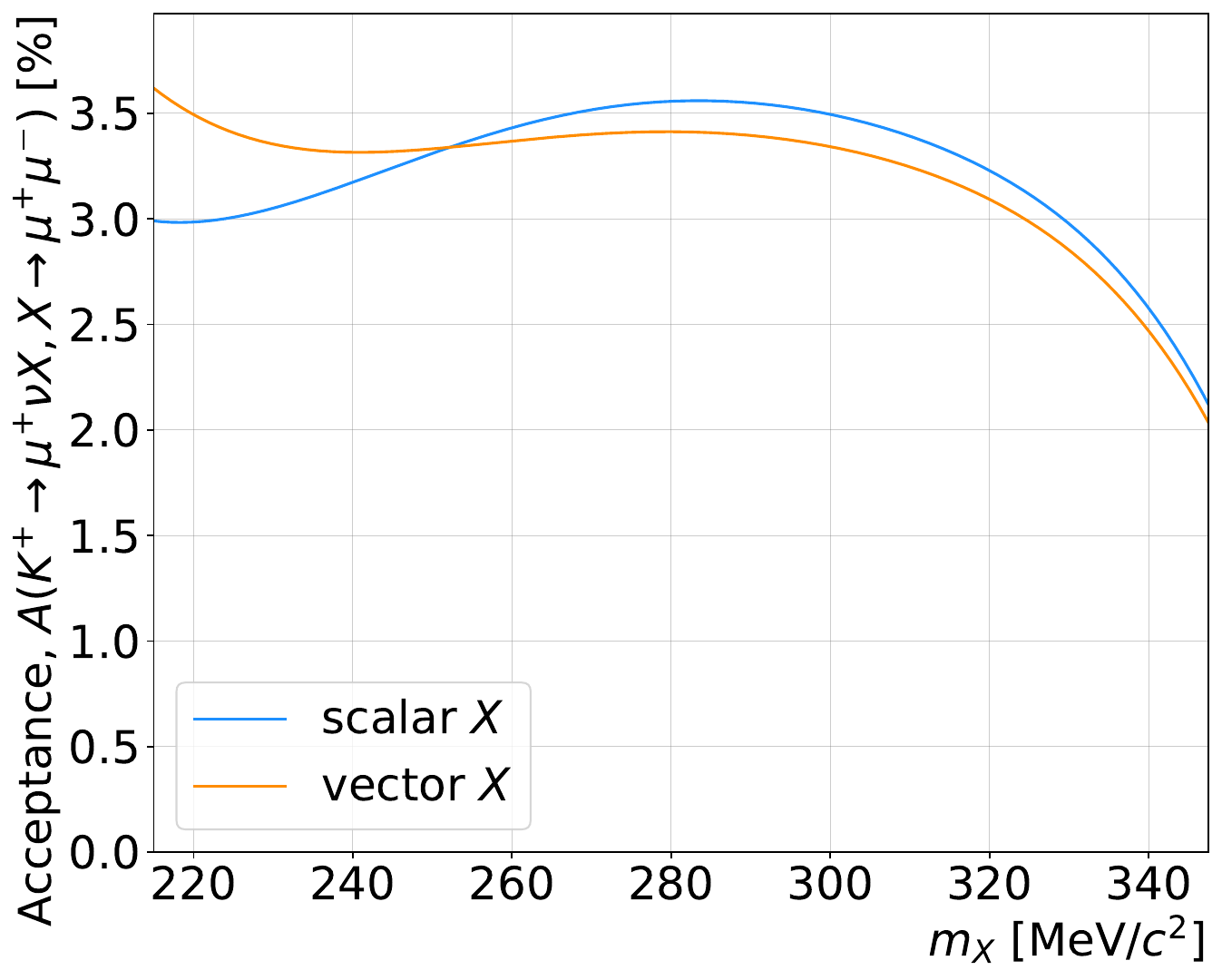}
\caption{}
\label{fig:kMnXaccept}
\end{subfigure}
\centering
\figvspace
\caption{(a) Numbers of expected and observed entries in each $m_X$ hypothesis, $\pm 1 \sigma$ Poisson confidence intervals; expected and observed upper limits at 90\% CL on the numbers of \kMnXXMM events. 
(b) Acceptances for the \kMnXXMM decay chain for $\tau_X=0$ in scalar and vector $X$ hypotheses.}
\label{fig:kMnX_N_acc}
\end{figure}

For each hypothesis, a $\pm \, 1.5\, \sigma_{m}$ wide signal mass window is considered. 
The number of expected entries in the signal window in the null hypothesis, $N_{\rm exp}$, is evaluated from polynomial fits to the data spectrum in $\pm \, 24 \, \sigma_{m}$ sidebands, excluding the signal window. 
A fourth-order polynomial is used to evaluate $N_{\rm exp}$ and its statistical uncertainty, while third- and fifth-order polynomials are used to evaluate the systematic uncertainty. 
The numbers of entries expected and observed, $N_{\rm obs}$, in each $X$ mass hypothesis are shown in Figure~\ref{fig:kMnX_ExpObsUL}.

\begin{figure}[p]
\vspace{-1mm}
\captionsetup[subfigure]{aboveskip=-1pt,belowskip=-1pt}
\centering
\begin{subfigure}{0.5\textwidth}
\includegraphics[width=0.96\textwidth]{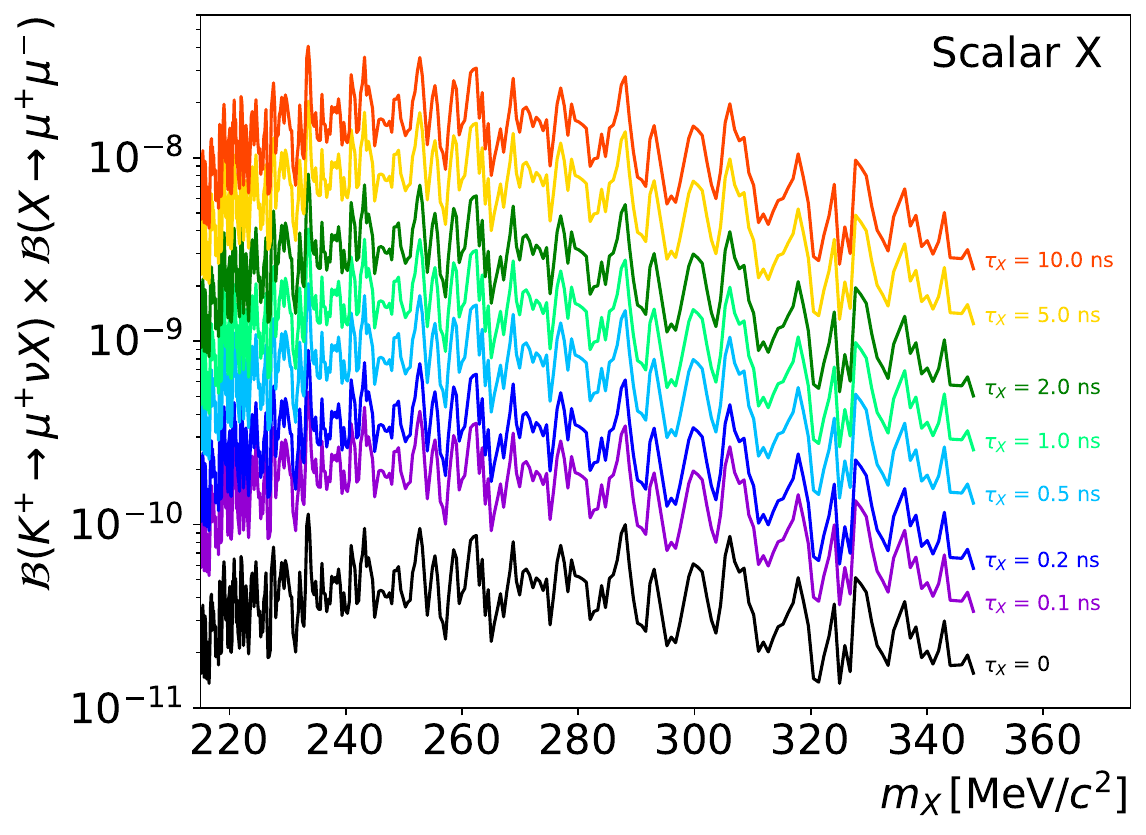}%
\caption{}
\end{subfigure}%
\begin{subfigure}{0.5\textwidth}
\includegraphics[width=0.96\textwidth]{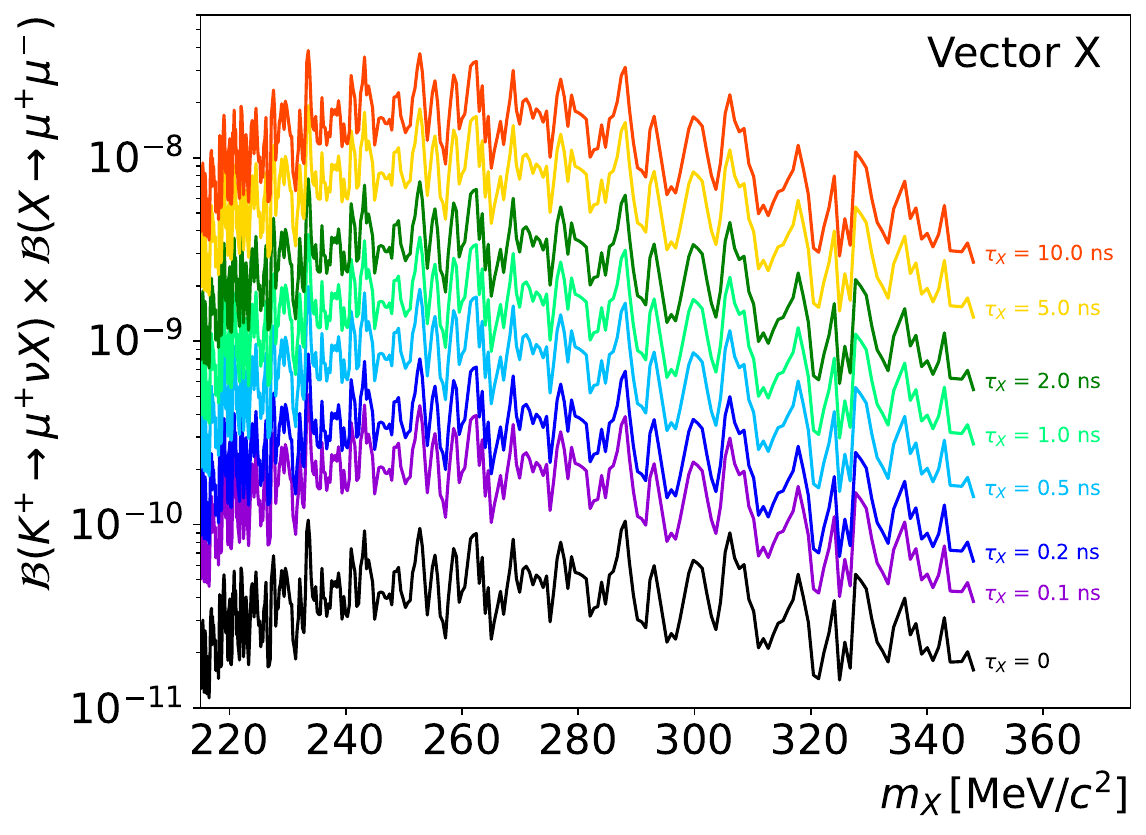}
\caption{}
\end{subfigure}
\figvspace
\caption{Upper limits on \BRprod at 90\% CL as functions of $m_X$ for a set of $\tau_X$ values in the scalar (a) and vector (b) $X$ hypotheses.}
\label{fig:kMnX_ULBRprod}
\end{figure}

\begin{figure}[p]
\vspace{-1mm}
\captionsetup[subfigure]{aboveskip=-1pt,belowskip=-1pt}
\centering
\begin{subfigure}{0.5\textwidth}
\includegraphics[width=0.96\textwidth]{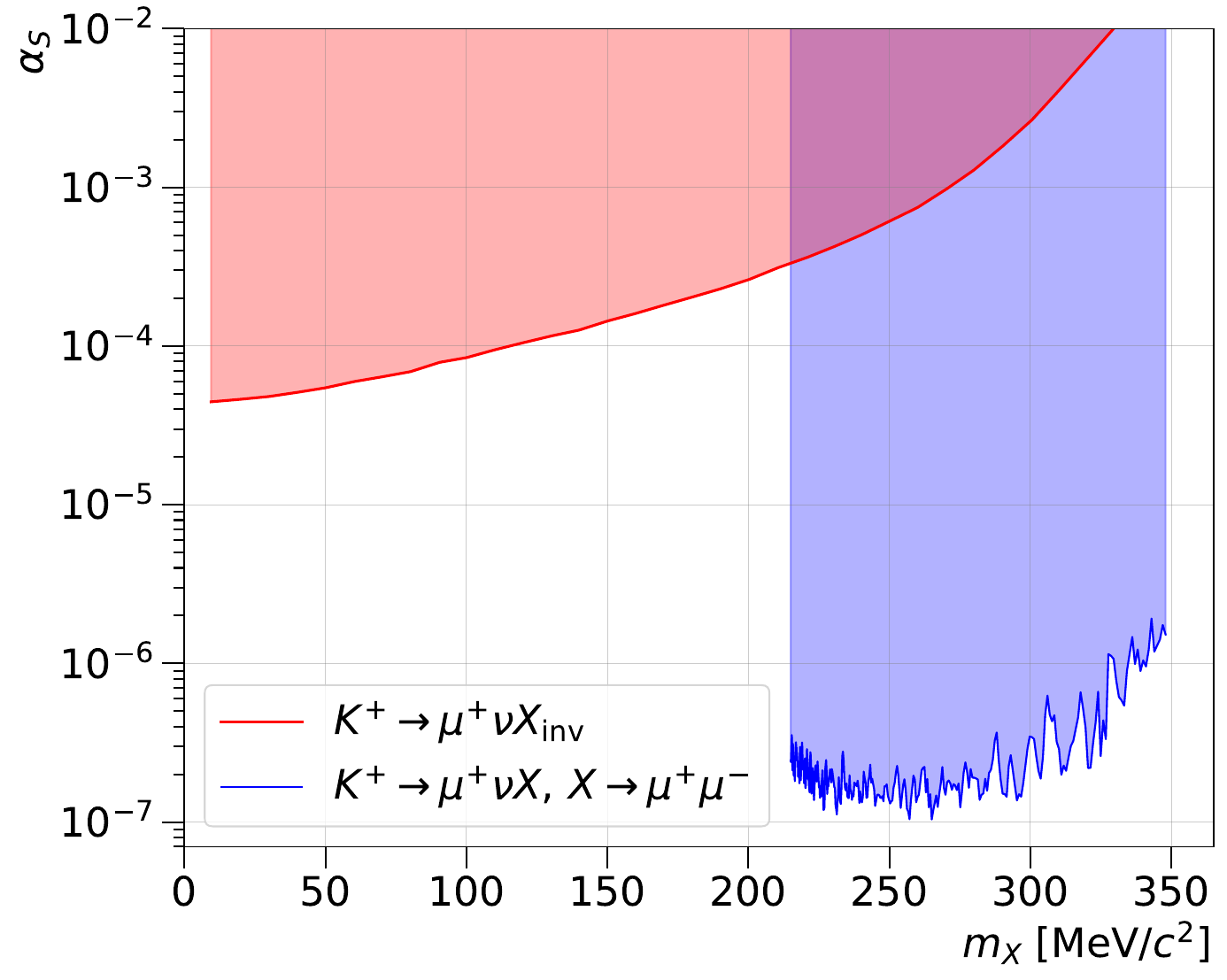}%
\caption{}
\end{subfigure}%
\begin{subfigure}{0.5\textwidth}
\includegraphics[width=0.96\textwidth]{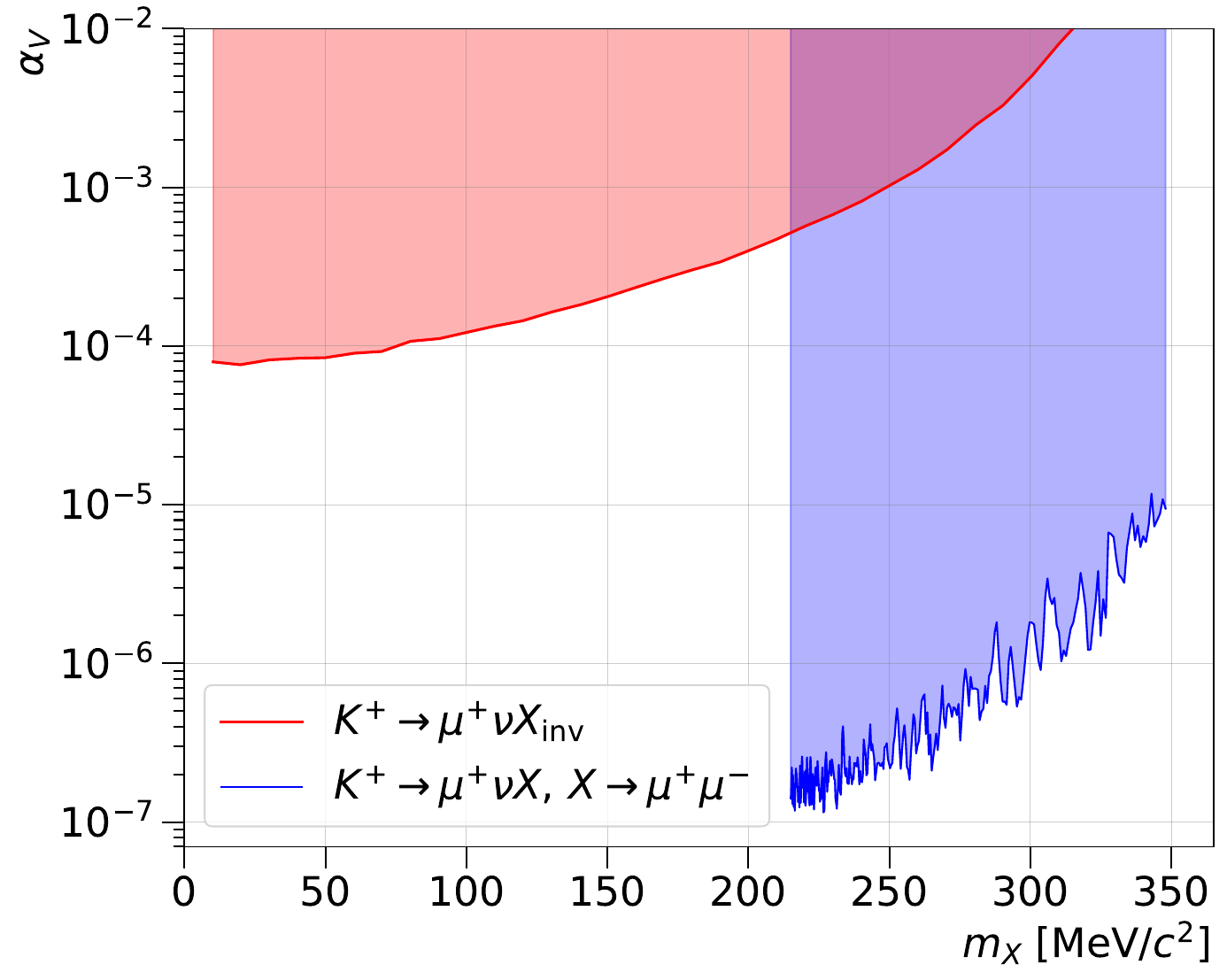}
\caption{}
\end{subfigure}
\figvspace
\caption{Constraints on the coupling strength of $X$ to muons as functions of $m_X$ for the scalar (a) and vector (b) $X$ hypotheses~\cite{kMnXXMM}. 
Results from this study and an earlier NA62 search for $K^+\to\mu^+\nu X_{\rm inv}$, where $X_{\rm inv}$ is unobserved~\cite{NA62kMnX}, are included.}
\label{fig:kMnX_ULcoupling}
\end{figure}

\newpage

No significant excess of $N_{\rm obs}$ over $N_{\rm exp}$ is identified in any mass hypothesis.
The maximum excess, at \qty{235}{\MeVcs}, corresponds to a local significance of $2.9$.
Upper limits on the number of detected \kMnXXMM events, $N_X$, established using the $\text{CL}_{\text{S}}$ method~\cite{CLs} are shown in  Figure~\ref{fig:kMnX_ExpObsUL}.
These limits are converted into upper limits on the product of branching ratios within a specific muonphilic force carrier model~\cite{kMnXXMM} using the relation
\begin{equation}
\BRprode = 
\frac{N_X}{N_{K} \times A(m_{X},\tau_{X})}.
\end{equation}
The acceptance, $A(m_X, \tau_X)$, is evaluated with simulations for several mean proper $X$ lifetimes, $\tau_X$, in scalar and vector $X$ hypotheses using the $K^+\to\mu^+\nu X$ decay density models~\cite{kMnXXMM} and assuming isotropic $X\to\mu^+\mu^-$ decay. The acceptance as a function of $m_X$ for $\tau_X=0$ is shown in Figure~\ref{fig:kMnXaccept}, and decreases with $\tau_X$ due to the three-track vertex requirement in the \Kmnmm selection. 
The effects of polarisation of the vector $X$ particle are negligible. 
Upper limits on \BRprod as functions of $m_X$ for a set of $\tau_X$ values are shown in Figure~\ref{fig:kMnX_ULBRprod}. 
They are converted into limits on the coupling parameter of $X$ to muons within the models considered~\cite{kMnXXMM}, accounting for the dependence of $\tau_X$ on the coupling parameter. 
The results are displayed in Figure~\ref{fig:kMnX_ULcoupling}, together with the constraints from an earlier NA62 search for $K^+\to\mu^+\nu X_{\rm inv}$, where $X_{\rm inv}$ is unobserved~\cite{NA62kMnX}.

%% file: Conclusions.tex
\section*{Conclusions}

The NA62 experiment has observed the rare decay \kMnMM for the first time, using data collected at the CERN SPS in 2017--2025. From 12338 decay candidates with an estimated background of $1331 \pm 82$ events, assuming form factors as computed within the lattice QCD framework and using ${\cal O}(\alpha)$ radiative corrections, the inclusive \kMnMMi branching ratio has been measured to be $(1.295 \pm 0.021)\times 10^{-8}$.

A search for a particle $X$ in the \kMnXXMM decay chain has been performed. Upper limits on \BRprod and the coupling parameter of $X$ to muons have been established within two specific muonphilic force carrier models.

%% file: Acknowledgements.tex
\newpage

\section*{Acknowledgements}

We are grateful to Giuseppe Gagliardi for significant contributions to the implementation of the lattice QCD form factors within NA62 simulations. We would like to thank Roberto Di Palma and Federico Mescia for discussions of the \Kmnmm decay phenomenology, and Kohsaku Tobioka and Diego Redigolo for their inputs on the $K^+\to\mu^+\nu X$ decay model.

\input{ack_2017-25}

%% file: ack_2017-25.tex




It is a pleasure to express our appreciation to the staff of the CERN laboratory and the technical staff of the participating laboratories and universities for their efforts in the operation of the experiment and data processing.

The cost of the experiment and its auxiliary systems was supported by the funding agencies of the collaborating institutes. We are particularly indebted to
F.R.S.-FNRS (Fonds de la Recherche Scientifique - FNRS) under grants 4.4512.10, 1.B.258.20, Belgium;
CECI (Consortium des Equipements de Calcul Intensif), funded by the Fonds de la Recherche Scientifique de Belgique (F.R.S.-FNRS) under grant 2.5020.11 and by the Walloon Region, Belgium;
NSERC (Natural Sciences and Engineering Research Council), grants SPAAJ-2018-0017, SAPPJ-2020-00026, and SAPPJ-2024-00027, Canada;
MEYS (Ministry of Education, Youth and Sports) grant LM 2018104, Czech Republic;
BMFTR (Bundesministerium f\"ur Forschung, Technologie und Raumfahrt), grants 05H18UMCNA, 05H21UMCNA, and 05H24UM5, Germany;
INFN (Istituto Nazionale di Fisica Nucleare), Italy;
MUR (Ministero dell'Universit\`a e della Ricerca), Italy;
CONACyT (Consejo Nacional de Ciencia y Tecnolog\'{i}a), Mexico;
IFA (Institutul de Fizica Atomica), grants
CERN-RO No. 1/16.03.2016, CERN-RO Nr. 10/10.03.2020, CERN-RO Nr. 06/03.01.2022,
and Nucleus Programme PN 19 06 01 04, Romania;
MESRS  (Ministry of Education, Science, Research and Sport), Slovakia; 
CERN (European Organization for Nuclear Research), Switzerland; 
SNSF (Swiss National Science Foundation), grant 219639, Switzerland;
STFC (Science and Technology Facilities Council), United Kingdom;
NSF (National Science Foundation) awards 1506088 and 1806430, U.S.A.;
ERC (European Research Council)  ``UniversaLepto'' advanced grant 268062, ``KaonLepton'' starting grant 336581, Europe.

Individuals have received support from:
Charles University (grants UNCE 24/SCI/016, PRIMUS 23/SCI/025), 
Ministry of Education, Youth and Sports (project FORTE CZ.02.01.01/\\00/22-008/0004632), Czech Republic;
Czech Science Foundation (grant 23-06770S);   
Agence Nationale de la Recherche (grant ANR-19-CE31-0009), France;
Deutsche Forschungsgemeinschaft (DFG Excellence Strategy - EXC 2094 - 390783311), Germany;
Ministero dell'Istruzione, dell'Universit\`a e della Ricerca (Futuro in ricerca 2012 grant RBFR12JF2Z), Italy;
Nuclemedica Soluciones, San Luis Potos\'{i}, Mexico;
Royal Society (grants UF100308, UF0758946), United Kingdom;
STFC (Rutherford Fellowships ST/J00412X/1,
ST/M005798/1), United Kingdom;
ERC (grants 268062, 336581 and starting grant 802836 ``AxScale'');
EU Horizon 2020 (Marie Sk\l{}odowska-Curie grants 701386, 754496, 842407, 893101, 101023808).


%% file: NA62phys_Run12Kmnmm_Nov2026.tex
\centerline{\bf The NA62 Collaboration}
\vspace{-0.5cm}

\begin{flushleft}
A.~T.~Akmete\orcidlink{0000-0002-5580-5477}$^{31}$,
R.~Aliberti\orcidlink{0000-0003-3500-4012}$^{31,a}$,
S.~Alibocus\orcidlink{0000-0002-9377-8852}$^{30}$,
F.~Ambrosino\orcidlink{0000-0001-5577-1820}$^{16}$,
R.~Ammendola\orcidlink{0000-0003-4501-3289}$^{24}$,
B.~Angelucci$^{9}$,
A.~Antonelli\orcidlink{0000-0001-7671-7890}$^{15}$,
G.~Anzivino\orcidlink{0000-0002-5967-0952}$^{18}$,
R.~Arcidiacono\orcidlink{0000-0001-5904-142X}$^{26,b}$,
T.~Bache\orcidlink{0000-0003-4520-830X}$^{1}$
% ...
\end{flushleft}

\vspace{-1.5cm}
\noindent
\footnotesize
\begin{flushleft}
$^{1}$School of Physics and Astronomy, University of Birmingham, Edgbaston, Birmingham, B15 2TT, UK.\\
% ...
$^{9}$School of Physics and Astronomy, University of Glasgow, Glasgow, G12 8QQ, UK.\\
% ...
$^{15}$INFN, Laboratori Nazionali di Frascati, 00044 Frascati, Italy.\\
$^{16}$INFN, Sezione di Napoli e Dipartimento di Fisica ``Ettore Pancini'', Universit\`a di Napoli Federico II, 80126 Napoli, Italy.\\
% ...
$^{18}$INFN, Sezione di Perugia e Dipartimento di Fisica e Geologia dell'Universit\`a, 06100 Perugia, Italy.\\
% ...
$^{24}$INFN, Sezione di Roma Tor Vergata, 00133 Roma, Italy.\\
% ...
$^{26}$INFN, Sezione di Torino e Dipartimento di Fisica dell'Università, 10125 Torino, Italy.\\
% ...
$^{30}$UCLouvain, Centre for Cosmology, Particle Physics and Phenomenology, CP3, 1348 Louvain-La-Neuve, Belgium.\\
$^{31}$Institut f\"ur Physik and PRISMA$^+$ Cluster of Excellence, Universit\"at Mainz, 55099 Mainz, Germany.\\
\end{flushleft}
\begin{flushleft}
% ...
$^{a}$Present address Institut f\"ur Kernphysik and Helmholtz Institute Mainz, Universit\"at Mainz, 55099 Mainz, Germany.\\
$^{b}$Also at Universit\`a degli Studi del Piemonte Orientale, 13100 Vercelli, Italy.\\
% ...

\end{flushleft}

%% file: main.bbl
\begin{thebibliography}{99}

\bibitem{Bijnens} J.~Bijnens, G.~Ecker and J.~Gasser,  Nucl. Phys. B {\bf 396} (1993) 81.
%
\bibitem{LatticeTuo} X.~Tuo {\it et al.}, Phys. Rev. D {\bf 105} (2022) 054518.
%
\bibitem{LatticeGagliardi} G.~Gagliardi {\it et al.}, Phys. Rev. D {\bf 105} (2022) 114507.
%
\bibitem{LatticeFF} R.~Di~Palma  {\it et al.}, \href{https://arxiv.org/abs/2605.22742v1}{arXiv:2605.22742v1}
%
\bibitem{LatticeBR} R.~Di~Palma  {\it et al.}, \href{https://arxiv.org/abs/2605.22727v1}{arXiv:2605.22727v1}
%
\bibitem{kMnMMlimit} M.~S.~Atiya {\it et al.}, Phys. Rev. Lett. {\bf 63} (1989) 2177.
%
\bibitem{kLnEE} A.A.~Poblaguev {\it et al.}, Phys. Rev. Lett. {\bf 89} (2002) 061803.
%
\bibitem{kEnMM} H.~Ma {\it et al.}, Phys. Rev. D {\bf 73} (2006) 037101.
%
\bibitem{kMnXXMM} G.~Krnjaic {\it et al.}, Phys. Rev. Lett. {\bf 124} (2020) 041802.
%
\bibitem{BeamDet} E.~Cortina~Gil {\it et al.}, JINST {\bf 12} (2017) P05025.
%
%
\bibitem{CedarH} A.~Bethani {\it et al.},  JINST {\bf 19} (2024) P05005.
%
\bibitem{Trigger} E.~Cortina~Gil {\it et al.}, JHEP {\bf 03} (2023) 122.
%
\bibitem{Geant4} J.~Allison {\it et al.}, Nucl. Instrum. Methods A {\bf 835} (2016) 186.
%
\bibitem{BFR_LSF} P.~Billoir, R. Fruhwirth and M.~Regler, Nucl. Instrum. Methods A {\bf 241} (1985) 115.
%
\bibitem{PDG} F.~Takahashi \textit{et al.}, Int. J. Mod. Phys. A {\bf 41} (2026) 2630011.
%
\bibitem{PiMM} E.~Cortina~Gil \textit{et al.}, JHEP \textbf{11} (2022) 011.
%
\bibitem{NA482PiMMlnv} J.R.~Batley {\it et al.}, Phys. Lett. B {\bf 769} (2017) 67.
%
\bibitem{CLs} A.L.~Read, J. Phys. G {\bf 28} (2002) 2693.
%
\bibitem{NA62kMnX} E.~Cortina~Gil \textit{et al.}, Phys. Lett. B {\bf 816} (2021) 136259.

\end{thebibliography}
